\PassOptionsToPackage{hyphens}{url}
\documentclass[aip,cha,reprint,amsmath,amssymb,nofootinbib]{revtex4-2}
\usepackage[T1]{fontenc}
\usepackage{lmodern,graphicx,booktabs,microtype,etoolbox}
\usepackage[hidelinks]{hyperref}
\AtBeginEnvironment{tabular}{\setlength{\tabcolsep}{3.5pt}}
\newcommand{\E}[1]{\ensuremath{10^{#1}}}
\newcommand{\ee}[2]{\ensuremath{#1\times10^{#2}}}
\newcommand{\cell}[2]{\parbox[t]{#1}{\raggedright #2\strut}}
\newcommand{\eps}{\varepsilon}
\newcommand{\zh}{\hat{\mathbf z}}
\hypersetup{pdftitle={How precisely must a snooker break be struck?},pdfauthor={Avner Kantor}}
\begin{document}

\title{How precisely must a snooker break be struck?}
\author{Avner Kantor}
\affiliation{The Federmann Center for the Study of Rationality, The Hebrew University of Jerusalem}
\affiliation{Israel Central Bureau of Statistics}

\begin{abstract}
How precisely must a snooker break be struck before its outcome is decided, and what sets that precision? We simulate hard breaks, at 9 to 20 m/s, with spinning balls and compliant contacts, and measure the fraction of outcomes that change when the stroke is shifted by ever smaller amounts. At the precision of a human hand that fraction is close to its ceiling: the aim decides little. For nine outcomes in ten to stay the same, the aim must be right to about \E{-5.3} at 9 m/s and \E{-7.1} rad at 14 m/s. The local exponent rises from about 0.2 near \E{-6} rad to about 0.7 near \E{-11} rad at 14 m/s. This is consistent with doubly transient chaos, but equally with smooth windows of widely different widths. A separately written simulator gives the same curve within sampling error from \E{-4} to \E{-8} rad, although it pots fewer balls. The precision needed follows the break's total error gain: across four strokes the gain grows about two-thousandfold and the measured precision shrinks roughly in inverse proportion, to within a factor of about six, and the trend also holds within a stroke. A sharper prediction, written down in advance, failed. Comparing nearby runs also exposed numerical artifacts that ordinary statistics miss, and all twelve of the best sampled breaks change with the time step; we propose checks for such simulations. The odds of potting many balls fall faster than geometrically. The best reproducible break we found pots eight.
\end{abstract}

\maketitle

\begin{quotation}
A hard snooker break sends 22 balls colliding for a few seconds before friction stops them. How precisely must the player strike the cue ball before the result is decided? We answer with a realistic simulation, shifting the stroke by ever smaller amounts and counting how often the set of potted balls changes. At the precision of a human hand the break is close to a game of chance. At finer precision fewer and fewer breaks stay undecided, slowly at first and then faster, until the stroke decides almost every one. How fine that is depends on the break: the more its collisions amplify a small error, the more precisely it must be struck. Reaching such precision in a simulation demands care, because small errors in the program can pass for chaos, and we show how to expose them. Potting many balls is rare: the best reproducible break we found pots eight, and whether any stroke pots all 21 stays open.
\end{quotation}

\section{Introduction}\label{sec:intro}

In earlier work we proved that, in an idealized model of snooker, there are layouts of the balls from which a single stroke pots all 21 object balls.\cite{kantor,kantorproof} The layouts were built for the purpose; whether a stroke can do the same from the opening position is an open conjecture. In that model the balls slow down and lose energy at each contact, but they do not spin, contacts are frictionless and involve two balls at a time, and the stroke is exact. Real balls slide and spin, the pack breaks up through many contacts at once, and the stroke comes from a hand that is far from exact. This paper asks two questions of a realistic break. How precisely must the stroke be set before the outcome is decided? And what sets that precision?

Coins, dice and roulette are deterministic machines whose outcomes look random because they are sensitive to how they are launched. Diaconis, Holmes, and Montgomery\cite{diaconis} showed that a tossed and caught coin lands on the side that started up about 51\% of the time, and Small and Tse\cite{small} predicted roulette outcomes from the measured motion of ball and wheel. For a bouncing coin or die the boundaries between outcomes grow more intricate with each bounce, so predicting the outcome takes finer initial conditions.\cite{strzalko,kapitaniak} They look fractal at finite resolution but are smooth under enough magnification, because dissipation ends the motion.\cite{strzalko,nagler} These studies follow one body and measure no exponent. The break is a richer case: 22 bodies, about 16 ball--ball collisions, and a few seconds of motion before everything stops.

Grebogi \emph{et al.}\cite{grebogi} and McDonald \emph{et al.}\cite{mcdonald} introduced the uncertainty exponent for dissipative systems with several attractors. Perturb each initial condition by $\eps$ and count the fraction $f(\eps)$ whose final state changes, the same kind of test we use. Then
\begin{equation}
f(\eps)\sim\eps^{\alpha},\qquad \alpha=D-d,\label{eq:unc}
\end{equation}
where $D$ is the dimension of phase space and $d$ the box-counting dimension of the basin boundary: $\alpha=1$ for a smooth boundary and $\alpha<1$ for a fractal one. Strictly, $\alpha$ is a limit as $\eps\to0$, and McDonald \emph{et al.}\ note that a correction such as $f\propto\eps\ln(1/\eps)$ leaves that limit unchanged. In their examples, though, $f(\eps)$ followed a single power law over many decades: $\alpha\approx0.2$ for a two-dimensional map, from $\eps\approx\E{-1}$ to \E{-10}.

Motter \emph{et al.}\cite{motter} showed, for a damped magnetic pendulum, that in undriven dissipative systems even the chaotic saddle is transient. The settling rate grows exponentially in time, because energy is lost exponentially, and the fitted exponent grows as $\eps$ shrinks, from about 0.70 near $\eps=\E{-5}$ to 0.87 near \E{-15}. They call this doubly transient chaos and argue that it is generic. Chen, Nishikawa, and Motter\cite{chen} found that such boundaries typically form ``slim fractals'': their effective dimension falls as the resolution is refined, so the exponent rises at fine scales. The worked examples of this effect are single-particle systems: a magnetic pendulum, a damped particle in a three-hill potential, a ball on a simplified roulette. We do not claim to discover it. We measure it in a realistic system of 22 colliding bodies and ask what sets its scale.

Earlier work on breaks and on few-body chaos asked related questions. Leerberg and Roth\cite{leerberg} simulated a 16-ball pool break and found qualitative sensitivity to the initial conditions, without measuring an exponent. Boekholt, Portegies Zwart, and Valtonen\cite{boekholt} followed the gravitational three-body problem to precisions near the Planck length; their exponent, for the fraction of irreversible solutions against integrator tolerance, is an analogue of ours rather than the same quantity. Berry,\cite{berry} presenting a calculation he credits to Chirikov, estimated that the uncertainty in a billiard ball's direction grows at each collision by about the ratio of the balls' separation to their radius, about 10 in his example, so that even the gravitational pull of a person a meter away makes the direction unpredictable after about nine collisions. Computational pool has aimed to pot one called ball per stroke,\cite{archibald} not as many balls as possible. Crutchfield \emph{et al.}\cite{crutchfield} described how chaos amplifies small uncertainties until prediction fails, with dice and billiards among their examples.

To our knowledge, four results are new. First, we measure the precision curve of a realistic many-ball system: how often the outcome changes as the stroke is shifted by \E{-2} down to \E{-13} rad. The local exponent rises toward fine scales, and a separately written simulator gives the same curve within sampling error from \E{-4} to \E{-8} rad (Sec.~\ref{sec:curve}). Second, we find a quantity that tracks its scale. The precision at which a given fraction of outcomes still changes varies inversely with the total error gain of the break: across four strokes the gain spans more than three decades, and the inverse law holds within a factor of about six; within a single stroke, breaks with a larger gain have narrower windows in nearly the same proportion (Sec.~\ref{sec:sets}). Third, we give tests for numerical artifacts in chaotic collision simulations. Comparing nearby runs and screening every break for impossible energy or travel exposed five errors in our own solvers that averages did not show. A sixth passed all these tests and was found only by reviewing the code. All twelve of the best sampled breaks change with the time step (Sec.~\ref{sec:test}). Fourth, we follow the probability of potting at least $k$ balls down to about \E{-6}, give exact strokes that pot up to eight balls and survive a change of time step, and give a range for the odds of potting all 21 (Sec.~\ref{sec:odds}).

Section~\ref{sec:model} describes the model and checks it against real pool breaks. Section~\ref{sec:test} tests the simulator. Section~\ref{sec:curve} measures the precision curve, and Sec.~\ref{sec:sets} explains its scale. Section~\ref{sec:odds} turns to the odds of potting many balls, Sec.~\ref{sec:pool} repeats the main measurements for pool, and Sec.~\ref{sec:disc} discusses.

\section{Model and methods}\label{sec:model}

\subsection{Equations of motion between events}\label{sec:motion}

We simulate the break as an event-driven system of 22 balls on a flat snooker table (10, 11 or 16 balls on a pool table, Sec.~\ref{sec:pool}). Between events each ball moves under friction with the cloth. Let $\mathbf v$ be the velocity of a ball of radius $R$, $\boldsymbol\omega$ its angular velocity, and $\zh$ the upward normal. The velocity of the contact point relative to the cloth is $\mathbf u=\mathbf v+R\,\zh\times\boldsymbol\omega$. While the ball slides, $\mathbf u\neq0$ and
\begin{equation}
\dot{\mathbf v}=-\mu_s g\,\frac{\mathbf u}{|\mathbf u|},\qquad
\dot{\boldsymbol\omega}_\parallel=\frac{5\mu_s g}{2R}\,\zh\times\frac{\mathbf u}{|\mathbf u|},\label{eq:slide}
\end{equation}
where $g$ is the acceleration of gravity, $\mu_s$ the sliding friction and $\boldsymbol\omega_\parallel$ the horizontal part of $\boldsymbol\omega$. The slip $\mathbf u$ keeps its direction while its length falls at the constant rate $\tfrac72\mu_s g$. Once it has vanished the ball rolls, with $\mathbf u=0$ and
\begin{equation}
\dot{\mathbf v}=-\mu_r g\,\frac{\mathbf v}{|\mathbf v|},\label{eq:roll}
\end{equation}
until it stops; $\mu_r$ is the rolling resistance. The spin about the vertical axis decays at a constant rate, independent of the other two phases.

In every phase the position is therefore a quadratic polynomial in time. The time of the next phase change is known exactly, and so is the time at which two balls touch: it is the first root of a quartic. The same holds for a ball reaching a cushion line, a jaw arc or a pocket circle. This is the method of event-based pool simulation, also used by pooltool.\cite{kiefl} The simulation jumps from event to event, with no time step, except inside multi-ball contacts.

Two details matter for precision (Sec.~\ref{sec:found}). When two sliding balls have almost the same acceleration, the quartic for their contact time is badly conditioned, because its two leading coefficients are rounding noise; the root finder then retries with those terms dropped. And when two touching balls move apart along curved paths, their next contact is still scheduled.

\subsection{Contacts}\label{sec:contacts}

\subsubsection{Contacts between balls}

When two balls meet, that contact and every other ball--ball contact on the table are integrated together with a compliant force law. For an overlap $\delta$ between two balls the normal force is
\begin{equation}
F=\max\!\left[0,\;k\,\delta^{3/2}+c\,\frac{\delta}{(\delta+\delta_0)^{3/4}}\,\dot\delta\right],\qquad \delta_0=\E{-8}\ \mathrm m.\label{eq:force}
\end{equation}
The first term is the Hertz law, with $k=\tfrac43E^*\sqrt{R/2}$ and $E^*=E/[2(1-\nu^2)]$ for balls of Young's modulus $E$ and Poisson ratio $\nu=0.34$. The second is the damping of Tsuji, Tanaka, and Ishida,\cite{tsuji} proportional to $\delta^{1/4}\dot\delta$, for which the restitution does not depend on impact speed. We set $c=\ee{1.0}{-6}\,k$ (SI units) to obtain the measured restitution. We have replaced $\delta^{1/4}$ by a form without its infinite slope at first contact, for the reason given in Sec.~\ref{sec:found}. The force is never attractive. In a head-on test of two balls the law gives restitution 0.890 at every impact speed from 0.3 to 10 m/s; the value measured for snooker balls is 0.89 (Ref.~\citenum{math14}).

Friction between balls opposes the slip at the contact and couples their spins. Its magnitude is $\mu(s)F$ at slip speed $s$, with
\begin{equation}
\mu(s)=\mu_0+\mu_1e^{-s/s_1},\label{eq:mu}
\end{equation}
$\mu_0=0.00995$, $\mu_1=0.108$ and $s_1=0.919$ m/s, Alciatore's fit to three data points of Marlow.\cite{alciatore} Inside the integration the direction of the friction is smoothed near zero slip by replacing $s$ by $(s^2+s_0^2)^{1/2}$, with $s_0=0.02$ m/s. This speed is a numerical setting, not a measured one; Sec.~\ref{sec:resolution} tests it.

The contact equations are integrated with a fourth-order Runge--Kutta scheme at a step of \ee{4}{-7} s. Every instant at which a contact begins or ends is located by regula falsi, and the step is cut there. Every ball on the table moves during the integration. A ball that touches no other follows its usual motion on the cloth and may strike a cushion; a ball pressed by another keeps the cloth force it had just before, which is small next to the contact force. This matters because the pack does not separate at once: its contacts follow one another for up to 3--6 ms in snooker, although a single contact lasts about 0.3 ms.

One kind of contact is treated differently. When two balls meet at a closing speed below 0.02 m/s, the contact is resolved as an instantaneous collision after which they separate at 0.01 m/s.

\subsubsection{Cushions}

Cushion impacts follow the impulse model of Han,\cite{han} with contact at height $7R/5$ above the cloth and cushion friction $\mu_c=0.14$ (Ref.~\citenum{math10}). The condition for the slip to stop is written in Coulomb form: the friction impulse cannot exceed $\mu_c$ times the normal impulse.

The restitution $e_c$ of this model is not a ratio of speeds. The impulse acts along the line from the contact point, above the ball's center, to the center, and the model keeps only its horizontal part. A ball rolling straight into the cushion slips throughout the impact and leaves at
\begin{equation}
\frac{v'}{v}=(1+e_c)\cos\theta\,(\cos\theta+\mu_c\sin\theta)-1,\qquad \sin\theta=\tfrac25,\label{eq:cushion}
\end{equation}
of its speed. Mathavan, Jackson, and Parkin\cite{math09} measured 0.818 (31 rolling shots at 0.28--3.5 m/s, straight-line fit). We set $e_c=1.04$ to match it; with $e_c=0.85$ the ball would leave at 0.65 of its speed. Although $e_c$ exceeds 1, apart from the minimum speed described below no impact raises the kinetic energy of translation and rotation: over 200\,000 random incoming states the largest ratio after to before is 0.9999. The measurement stops at 3.5 m/s, while 14\% of cushion impacts in a 14 m/s break, and 23\% at 20 m/s, are faster. Section~\ref{sec:sens} therefore varies $e_c$ from 0.98 to 1.19, which spans the measured rebound of 0.77--0.95 (the quadratic fit of Ref.~\citenum{math09}).

After an impact the ball's speed away from the cushion is set to at least 1 cm/s, so that a slow, grazing ball cannot stay in contact. In 300 breaks at 14 m/s this happens in 10 of 7\,422 cushion impacts. This rule can add a little energy to a ball that is almost at rest: in a second sample of 300 breaks it did so in 2 of 7\,442 impacts, by at most \ee{5}{-5} J/kg.

\subsubsection{Pockets}

The pocket geometry (jaw lines, jaw arcs and pocket circles) follows the pocket-table parametrization of pooltool (its documentation, ``Table Specification,'' version 1.0.1; the package is described in Ref.~\citenum{kiefl}). A ball is potted when its center enters the pocket circle.

\subsection{Parameters}\label{sec:param}

Table~\ref{tab:param} lists the snooker parameters. The pool parameters and their sources are in the supplementary material.

\begin{table*}[t]
\caption{Snooker parameters of the model, and the assumed human errors.}\label{tab:param}
\centering\small
\begin{tabular}{@{}lll@{}}
\toprule
Parameter (unit) & Value & Source\\
\midrule
Ball diameter (mm) & 52.5 & rule,\cite{wpbsa} Sec.~1, 2(b)\\
Ball mass (kg) & 0.1406 & measured\cite{math10}\\
Table (mm) & $3569\times1778$ & rule,\cite{wpbsa} Sec.~1, 1(a)\\
Cloth sliding friction $\mu_s$ & 0.212 & measured, mean\cite{math10}\\
Rolling resistance $\mu_r$ & 0.0128 & measured\cite{math09}\\
Sidespin decay (rad/s$^2$) & 22 & from source\cite{math14}\\
Ball--ball restitution & 0.89 & measured\cite{math14}\\
Ball--ball friction & Eq.~(\ref{eq:mu}) & fit to data\cite{alciatore}\\
Cushion contact height & $7R/5$ & from source\cite{math10}\\
Cushion friction $\mu_c$ & 0.14 & from source\cite{math10}\\
Cushion restitution $e_c$ & 1.04 & calibrated to a rebound of 0.818 (Ref.~\citenum{math09})\\
Young's modulus of the balls $E$ (GPa) & 5.84 & assumed; none published\\
Pocket mouths, corner and middle (mm) & 80.1 and 84.6 & assumed; none published\\
\midrule
Aim error (standard deviation) & 0.25\textdegree & assumed\\
Speed error & 4\% & assumed\\
Tip offset error & $0.05R$ & assumed\\
Cue-ball placement error & 1 mm & assumed\\
\bottomrule
\end{tabular}
\end{table*}

Two of the physical inputs have no published source. Young's modulus of the balls sets the duration of a single contact, about 0.3 ms, and, as Sec.~\ref{sec:sens} shows, barely affects the results. As for the pockets, no governing body publishes their dimensions: tournament pockets are cut to physical templates that have never been released, and the current rules state only where the pockets are (Ref.~\citenum{wpbsa}, Sec.~1, 1(g)). We take mouths of 80.1 mm (corner) and 84.6 mm (middle), measured between the cushion noses at the cushion face, at the tight end of the informally reported range. Wider mouths, 84/87 mm and 88.9/92 mm, raise the potting rate from 0.54 to 0.58 and 0.62 balls per break, but $f(\eps)$ barely moves: at \E{-6} rad it is 0.19, 0.21 and 0.21. The jaw radii and pocket depths have no documented value; we treat them as free model parameters.

\subsection{The stroke and the human}\label{sec:human}

The stroke has six numbers: the cue-ball position $(x,y)$, the aim angle, the speed, and the side and height of the cue-tip contact. These set the cue ball's initial velocity and spin. The colors stand on their spots, with the pink 0.1 mm from the apex red, and the reds are racked with random gaps of up to 0.4\% of $R$, 0.1 mm (mean 0.2\%): the rack is spaced 0.1\% wider than touching, and each red is displaced by up to 0.1\% of $R$. The size of the gaps is our inference from the ball tolerance in the rules, which give no rack tolerance.

A human break is the nominal stroke plus independent Gaussian errors, listed at the foot of Table~\ref{tab:param}. All four are assumptions: we found no measurement of a player's shot-to-shot error in these quantities. They set only the ensemble of starting strokes. Every precision result in this paper is measured by shifting one stroke number of a given break by a controlled amount $\eps$, so the human errors enter those results only through the choice of starting breaks. They do set the entropy of the outcome (Sec.~\ref{sec:bits}) and the odds of Sec.~\ref{sec:odds}.

The front stroke is aimed $3R$ to the side of the apex red, at 9, 14 and 20 m/s. The cue ball passes the apex and first strikes a red on the edge of the pack, in the second or third row. The side stroke, at 14 m/s with the tip $0.4R$ above center, is aimed at the back row, $2R$ from its center. These are hard strokes. The pool break speeds we found in the literature are 10.7 m/s, measured, and 11--13 m/s, quoted for a powerful break (supplementary material), so 14 m/s is above them and 20 m/s far above. A player who also wants to leave the opponent a difficult shot has reason to break more softly; we found no measurement of break speeds in play. We therefore add the front stroke at 5 m/s to the main measurement. The pool strokes are described in the supplementary material.

\subsection{What the model leaves out}\label{sec:leaves}

The model is two-dimensional, so the cue ball cannot leave the table. There is no cloth nap and no ball wear. The cue-tip impact itself is not modeled: the stroke starts from the cue ball's velocity and spin. These omissions limit how far the model's predictions transfer to real tables. The results of Secs.~\ref{sec:curve} and~\ref{sec:sets} concern how the outcome depends on the stroke, not how many balls are potted. We expect them to depend less on such details, and we check the precision curve against a second, separately written simulator (Sec.~\ref{sec:pt}).

\subsection{Agreement with real breaks}\label{sec:real}

We found no dataset of snooker break outcomes. For pool, live statistics from 2025 professional events give a direct check.\cite{atla,atlb} They were posted on a public forum by a spectator who recorded every break from the streamed tables, and they are not peer-reviewed; the same holds for the rebound test used to set the pool cushion (supplementary material). With professional pockets and no parameter tuned to these numbers, the simulated breaks make at least one ball without a foul in 0.43--0.48 of 10-ball breaks, against 0.53 at the 2025 world championship, and in 0.45--0.49 of 8-ball breaks, against 0.49. They pot 0.62--0.71 balls per 10-ball break, against 0.60, and 0.66--0.75 per 8-ball break, against 0.70. Each case has 10\,000 simulated breaks, and the range is between a cue ball at the center and one at the side. Wider pockets do not change the agreement (supplementary material).

Nine-ball does not match. The simulated rate of making a ball is 0.29--0.31 with random rack gaps, against 0.77 (83 of 108 breaks) at the 2025 Mosconi Cup.\cite{atlc} Professional 9-ball is racked with a template that leaves the balls almost touching; simulating it raises the rate, but only to 0.37--0.53. The gap probably comes from what the model leaves out: the professionals' choice of cue-ball position and speed, and squirt and jump. We report it as a limitation.

\subsection{Use of AI tools}\label{sec:ai}

We used Claude (Anthropic, San Francisco; models Claude Fable 5.2, Opus 5.5 and Opus 5.6, December 2026), a large language model, through Claude Code, because the study needed a purpose-built simulator and many numerical experiments. Under the author's direction it wrote the simulation and analysis code, designed and ran the experiments, found the errors of Sec.~\ref{sec:test}, searched the literature, compared our statements about the cited papers with their full texts, and helped draft the text. The author chose the research questions, checked the results, decided what enters the paper, and takes responsibility for it. The simulator, the figure data and the exact strokes are public (Data availability), so the figures can be redrawn and the strokes replayed without the AI tool.

\section{Testing a chaotic simulator for numerical artifacts}\label{sec:test}

A paper about precision must first show how precise its simulator is. This section gives the test we used, what it found, and the resolution it leaves.

\subsection{The test}\label{sec:thetest}

Our main measurement is $f(\eps)$, the fraction of outcomes that change when one stroke number is shifted by $\eps$ (Sec.~\ref{sec:curve}). In a chaotic system $f(\eps)$ falls as $\eps$ shrinks, and for a smooth, deterministic map it must eventually fall in proportion to $\eps$, or vanish, once $\eps$ is smaller than every window. A numerical error that does not shrink with $\eps$ leaves a floor instead: below some $\eps$, $f$ stays roughly constant. Equivalently, the separation between a reference trajectory and a shifted one stops scaling with the shift.

To interpret a floor we rerun the test at several time steps. A discretization error moves with the time step. Rounding need not; it shows as changed outcomes at shifts near the last digit of the arithmetic, \E{-15} rad here, where no physical cause is left. The fine structure of the break itself moves with neither: outcomes change at small $\eps$, their number does not depend on the time step, and it falls as $\eps$ shrinks further.

A plain Monte Carlo study cannot see a floor, because it never asks about precision. Yet a floor at a few percent changes every exponent below it.

\subsection{What the test found}\label{sec:found}

\begin{figure}[t]
\centering\includegraphics{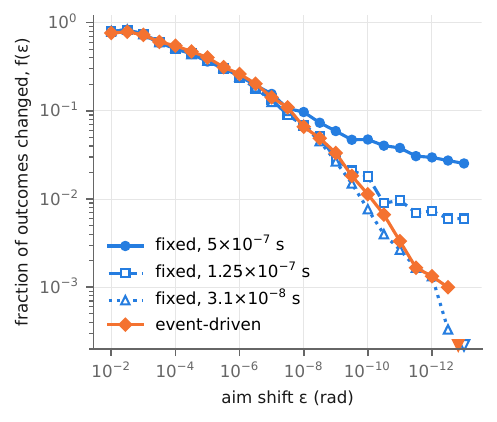}
\caption{A numerical floor and how the test exposes it. Fraction of human breaks whose set of potted balls changes, $f(\eps)$, when the aim is shifted by $\eps$ (one random sign per break), for the same 3000 breaks at 14 m/s simulated with two pack solvers. The earlier one integrates multi-ball contacts with a fixed time step $\Delta t$ and does not locate when contacts begin or end; it is shown at $\Delta t=\ee{5}{-7}$ s (filled circles), \ee{1.25}{-7} s (open squares) and \ee{3.1}{-8} s (open triangles). The other is event-driven (diamonds). At the two larger steps $f$ flattens at fine shifts and is still 2.5\% and 0.6\% at \E{-13} rad; at the smallest step no level is left. The level falls with $\Delta t$, so it is numerical. The smallest-step and event-driven curves keep falling and reach zero at \E{-13} rad (downward triangles on the axis). Both are earlier versions of the simulator, before the later fixes of Sec.~\ref{sec:found}.}\label{fig:floor}
\end{figure}

Six errors were found and removed (Table~\ref{tab:errors}). The first belongs to an earlier, fixed-step version of the pack solver (Fig.~\ref{fig:floor}); the other five were in event-driven versions of the solver. The supplementary material tells each story in full. The first three are floors, found by the test of Sec.~\ref{sec:thetest}. The next two are rare failures, which leave averages almost untouched but dominate the extremes, and that is where a study of how many balls a break can pot looks.

The sixth passed every test above. The solver moved only the balls within 5 mm of a contact and held the others still while the contact lasted. The lag this causes is the ball's speed times the duration of the contact, whatever the time step and whatever the shift, so neither test can see it: the wrong simulation is smooth and converges. It was found by reading the code. With every ball moving, the averages change little (all results in this paper are from the corrected solver), but the outcome of a single break changes in 31\% of breaks at 14 m/s and 51\% at 20 m/s, and most of the record breaks found before the correction are gone. A test for floors shows that a simulation is precise, not that it is right.

\begin{table*}[t]
\caption{Numerical errors found, in the order of the text.}\label{tab:errors}
\centering\small
\begin{tabular}{@{}llll@{}}
\toprule
Error & How it showed & Cause & What it affected\\
\midrule
\cell{22mm}{Fixed-step pack solver} & \cell{42mm}{$f(\eps)$ flattens at fine shifts and is still 2.5\% at \E{-13} rad; at a step four times smaller, 0.6\%} & \cell{42mm}{contacts not located in time} & \cell{42mm}{every exponent below \E{-7} rad}\\[2pt]
\cell{22mm}{Contact law} & \cell{42mm}{separations stop scaling with the shift below about \E{-10} rad; the level falls with the time step} & \cell{42mm}{the damping term $\propto\delta^{1/4}$ turns rounding noise in the overlap $\delta$ into a velocity kick of order \E{-8} m/s} & \cell{42mm}{the error gain at the first impact, and the predicted windows of Sec.~\ref{sec:margins}}\\[2pt]
\cell{22mm}{Ball joining the pack} & \cell{42mm}{outcomes change at shifts of \E{-15} rad} & \cell{42mm}{the moment at which a nearby ball joined the pack depended on rounding, a jump of about \E{-6} m} & \cell{42mm}{averages by 2\% or less, but a floor at 9 m/s and the choice of extreme breaks}\\[2pt]
\cell{22mm}{Missed contact} & \cell{42mm}{energy jumps in 0.2\% of breaks} & \cell{42mm}{badly conditioned quartic for two balls with nearly equal accelerations} & \cell{42mm}{apparent records of 7 balls in snooker and 6 in 10-ball pool, both false}\\[2pt]
\cell{22mm}{Missed re-contact} & \cell{42mm}{total ball travel above three times the median, in five breaks} & \cell{42mm}{the next contact of two balls just separated was never scheduled} & \cell{42mm}{0.1\% of trajectories or fewer}\\[2pt]
\cell{22mm}{Balls held still} & \cell{42mm}{by no test; found by reading the code} & \cell{42mm}{balls more than 5 mm from a contact stood still while it lasted, up to several milliseconds} & \cell{42mm}{averages within their errors, but single breaks and most record breaks}\\
\bottomrule
\end{tabular}
\end{table*}

After the fixes, a few outcomes still change at fine shifts: at \E{-12} rad and contact time steps of 4, 2 and $1\times\E{-7}$ s, 0, 2 and 3 of 4\,000 replays change at 14 m/s, and 111, 118 and 111 of 12\,000 at 20 m/s (in 56, 54 and 54 of 3\,000 breaks). At 20 m/s the number does not depend on the time step, so we read these changes as the break's own fine structure; at 14 m/s there are too few to tell. At \E{-15} rad no replay of 4\,000 changes at 14 m/s, at any of the three steps; at 20 m/s 1, 2 and 0 of 2\,000 do, which is rounding.

\subsection{Extreme breaks and the time step}\label{sec:extreme}

The breaks that pot the most balls in our rare-event sampling (Sec.~\ref{sec:odds}) are clean in energy and travel, but all twelve pot different balls at one or more of three other contact time steps (half, a quarter and twice the working step). They are not errors in the sense above. They are outcomes whose tolerance windows are narrower than the solver's sensitivity to its own time step, which acts like an aim shift of about \E{-8} rad.

Studies of rare events select exactly the trajectories where such failures hide. We therefore screen every run for breaks whose total ball travel exceeds three times the median; after the fixes there are none. We replay every snooker break we report as a record event by event and check that its kinetic energy never rises. And we accept a break as a record only if it pots the same balls at four contact time steps (Sec.~\ref{sec:exact}).

\subsection{Resolution of the simulator}\label{sec:resolution}

After the fixes, the separation one second into the break scales with the aim shift from \E{-10} down to \E{-12} rad: the ratio per factor of 100 is 99.8--100 for the four snooker strokes and 95--100 in pool. Between \E{-12} and \E{-14} rad it falls to 30--43 in snooker and 7--22 in pool. Our simulator therefore resolves the aim to about \E{-13} rad, or 43 bits. No precision result in this paper is claimed below that limit, and values of $f$ at \E{-13} rad itself are upper bounds.

The limit says how small a shift the simulator can tell apart at a fixed time step. It does not say that an individual break is computed correctly to that precision: a change of time step moves a break as much as an aim shift of about \E{-8} rad. Below that scale our results are statements about many breaks, not about any one of them. We tested this by halving the contact time step. The outcome of a break then changes in 6.8\% of 3\,000 breaks at 14 m/s and 22.8\% at 20 m/s, slightly more often than for an aim shift of up to \E{-8} rad. But $f(\eps)$ agrees between the two steps within its 95\% intervals from \E{-8} to \E{-11} rad at both speeds; at 14 m/s and \E{-11} rad too few outcomes change for a sharp comparison.

The smoothing speed $s_0$ of the ball--ball friction acts in the same way. Setting it to 0.01 or 0.005 m/s instead of 0.02 changes the outcome of about 31\% of breaks at 14 m/s and 53\% at 20 m/s (1\,500 breaks each). The averages hold: of 24 comparisons of the potting rate and of $f(\eps)$ from \E{-2} to \E{-10} rad, 23 paired differences have a 95\% interval that contains zero, about as many as chance allows. The exception is $f(\E{-10})$ at 20 m/s and the smallest $s_0$, 0.075 against 0.056.

\section{The precision curve}\label{sec:curve}

\subsection{The measurement}\label{sec:meas}

We take a human break (Sec.~\ref{sec:human}), shift one stroke number by a random amount $\eta$ drawn uniformly from $[-\eps,\eps]$, and replay it. The outcome $B$ is the set of object balls potted, and the changed-outcome fraction is
\begin{equation}
f(\eps)=\Pr\left[\,B(\theta+\eta)\neq B(\theta)\,\right],\label{eq:f}
\end{equation}
where $\theta$ is the shifted stroke number and the probability is over breaks and shifts. The main measurement shifts the aim: 3\,000 breaks per stroke, four replays per precision, and eleven precisions from \E{-2} to \E{-12} rad. A smaller one shifts any of the six stroke numbers, chosen at random for each replay: 120 breaks per stroke, 30 replays per precision, down to \E{-13} (in radians for the aim, meters for the cue position, relative units for the speed and ball radii for the tip offset).

The local exponent is
\begin{equation}
\alpha(\eps)=\frac{d\ln f}{d\ln\eps},\qquad\text{estimated as}\quad
\frac{\ln[f(\eps_1)/f(\eps_2)]}{\ln(\eps_1/\eps_2)}\label{eq:alpha}
\end{equation}
between two precisions $\eps_1$ and $\eps_2$. For a self-similar boundary it is constant. On a one-dimensional slice, $1-\alpha$ is the effective, scale-dependent dimension of the boundary, $D_{\mathrm{eff}}(\eps)=N-d\ln f/d\ln\eps$ with $N=1$, as used by Chen, Nishikawa, and Motter,\cite{chen} who credit it to earlier work.

\begin{figure*}[t]
\centering\includegraphics[width=\linewidth]{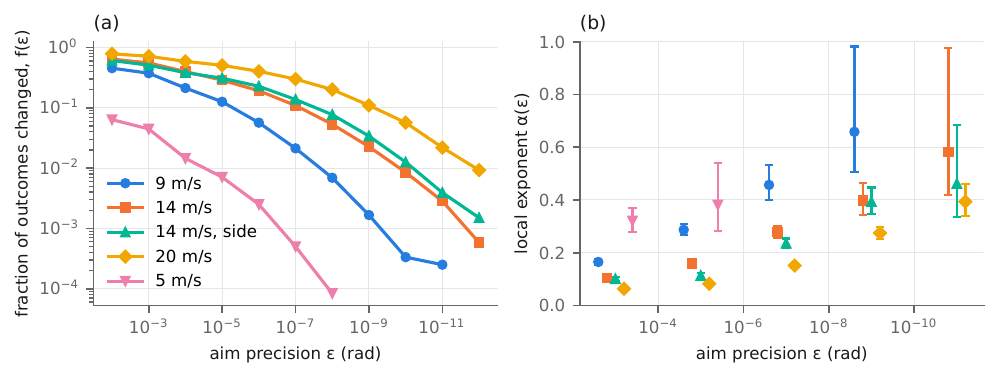}
\caption{The exponent rises as the aim gets finer. (a) Fraction of replays whose outcome changes, $f(\eps)$, when the aim of a human break is shifted uniformly within $\pm\eps$, for five snooker strokes (3\,000 breaks per stroke, four replays per precision). Points with $f=0$ are not shown. (b) Local exponent over two-decade intervals in $\eps$, with 95\% bootstrap intervals over breaks (Table~\ref{tab:alpha}); the points of the strokes are spread sideways, and one without an upper limit is left out.}\label{fig:curve}
\end{figure*}

Figure~\ref{fig:curve}(a) shows $f(\eps)$ for the aim. For the front stroke at 14 m/s it falls from 0.64 at \E{-2} rad to 0.19 at \E{-6}, 0.023 at \E{-9} and 0.0006 at \E{-12} rad (all values are in the supplementary material). The exponent over two decades at a time rises toward fine scales [Table~\ref{tab:alpha} and Fig.~\ref{fig:curve}(b)].

The low exponents at coarse aim need care, because $f$ cannot exceed, apart from sampling noise, the probability $f_\infty$ that two unrelated breaks differ: 0.07, 0.48, 0.66, 0.60 and 0.80 for the five strokes, in the order of the table. At \E{-2} rad $f$ is at or near that ceiling (0.06, 0.45, 0.64, 0.61 and 0.79), so the first column mostly shows saturation: at the precision of a human hand the aim decides almost nothing. To remove the ceiling we replace $f$ in Eq.~(\ref{eq:alpha}) by $-\ln(1-f/f_\infty)$. The first column then carries almost no information, but the rise beyond it remains. Between the second and third columns the corrected exponent goes from 0.33 to 0.47 (9 m/s), 0.22 to 0.30 (front, 14 m/s), 0.16 to 0.27 (side) and 0.14 to 0.19 (20 m/s), rises of 0.13 [0.07, 0.21], 0.09 [0.06, 0.12], 0.11 [0.08, 0.13] and 0.05 [0.04, 0.07].

A separate, larger sample gives the same curve at 14 m/s. In 6\,000 other breaks with four aim shifts each, $f$ is 0.201, 0.117, 0.059, 0.023, 0.0083, 0.0020 and 0.0004 from \E{-6} to \E{-12} rad. Decade by decade the exponent is 0.24 [0.22, 0.25], 0.29 [0.27, 0.32], 0.42 [0.38, 0.47], 0.44 [0.36, 0.52], 0.62 [0.48, 0.80] and 0.68 [0.41, 1.14]. Removing the ceiling raises the first of these by 0.04, the second by 0.02 and the rest by 0.01 or less.

\begin{table*}[t]
\caption{Local exponent of the aim over two-decade intervals in $\eps$ (rad), with 95\% bootstrap intervals over breaks, not corrected for the ceiling of $f$. A resample in which no replay changes at the finer end counts as an infinite exponent. A dash: no replay changed at the finer end, or an infinite upper limit.}\label{tab:alpha}
\centering\small
\begin{tabular}{@{}llllll@{}}
\toprule
Stroke & \E{-2} to \E{-4} & \E{-4} to \E{-6} & \E{-6} to \E{-8} & \E{-8} to \E{-10} & \E{-10} to \E{-12}\\
\midrule
Front 5 m/s & 0.32 [0.28, 0.37] & 0.38 [0.28, 0.54] & 0.74 [0.50, ---] & --- & ---\\
Front 9 m/s & 0.16 [0.15, 0.18] & 0.29 [0.27, 0.31] & 0.46 [0.40, 0.53] & 0.66 [0.51, 0.98] & ---\\
Front 14 m/s & 0.10 [0.10, 0.11] & 0.16 [0.15, 0.17] & 0.28 [0.26, 0.30] & 0.40 [0.34, 0.47] & 0.58 [0.42, 0.98]\\
Side 14 m/s & 0.10 [0.09, 0.11] & 0.11 [0.10, 0.12] & 0.24 [0.22, 0.25] & 0.39 [0.35, 0.45] & 0.46 [0.34, 0.69]\\
Front 20 m/s & 0.06 [0.06, 0.07] & 0.08 [0.08, 0.09] & 0.15 [0.14, 0.16] & 0.27 [0.25, 0.30] & 0.39 [0.34, 0.46]\\
\bottomrule
\end{tabular}
\end{table*}

Harder strokes stay undecided to finer scales. At \E{-8} rad $f$ is 0.0001 at 5 m/s, 0.007 at 9 m/s, 0.053 at 14 m/s and 0.20 at 20 m/s. Of the 12\,000 replays per stroke at \E{-12} rad none changes at 5 or 9 m/s, 7 change at 14 m/s and 111 at 20 m/s. In the smaller measurement every stroke number shows the same behavior.

The exponent does not settle at 1, the value for a smooth boundary, in the range we can measure, although at the finest scales the intervals are wide and one includes 1. It must get there in the end, because a break has finitely many collisions, so what is informative is the scale at which the curve steepens, not the fact that it does.

A rising exponent is what doubly transient chaos predicts:\cite{motter} the system is chaotic for a while and then settles, and the boundary is a slim fractal.\cite{chen} Our data are consistent with it. They do not prove it, since any finite sequence of collisions must end in a smooth boundary (Sec.~\ref{sec:why}). What is new here is the measurement in a many-body collision system, and a quantity that tracks its scale (Sec.~\ref{sec:sets}).

\subsection{A second simulator}\label{sec:pt}

We repeat the measurement with pooltool 1.0.1 on our table and parameters, on the same 300 breaks (the package is described in Ref.~\citenum{kiefl} for version 0.4.1; the model details below are from its documentation and code). Pooltool was written separately, by others, but the comparison is not fully independent: both programs use the same table, pocket geometry and friction law. Pooltool is event-based and resolves the pack as a sequence of instantaneous pairwise collisions. Its cushion model is a Stronge-type compliant model, which takes our cushion restitution and friction; the settings are in the supplementary material. Ball--ball collisions use its frictional inelastic model with the friction law of Eq.~(\ref{eq:mu}).

\begin{figure*}[t]
\centering\includegraphics[width=\linewidth]{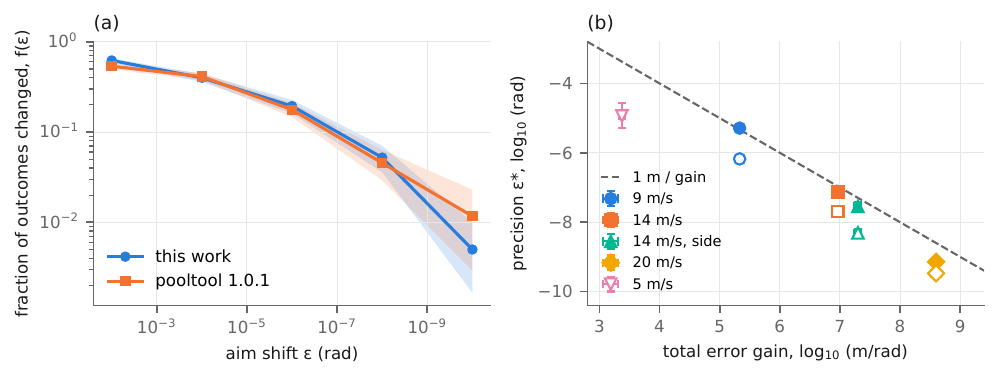}
\caption{A second simulator, and the precision against the total gain. (a) $f(\eps)$ for the same 300 human breaks of the front stroke at 14 m/s in our simulator and in pooltool 1.0.1 (Sec.~\ref{sec:pt}), with the same aim shifts, uniform within $\pm\eps$, 8 per break and precision. Bands: 95\% bootstrap intervals over breaks; the lower edge at \E{-10} rad is close to the axis. (b) Precision $\eps^*$ at which one outcome in ten still changes, read from Fig.~\ref{fig:curve}(a), against total error gain (median, 3\,000 breaks per stroke) for the four strokes of Sec.~\ref{sec:gain} (filled symbols). Open symbols: the precision at which $f$ is one tenth of its ceiling $f_\infty$, for these strokes and for the soft one at 5 m/s. Bars, often smaller than the symbols: 95\% bootstrap intervals over breaks. Dashed line: Eq.~(\ref{eq:law}) with $\ell=1$ m.}\label{fig:pt}
\end{figure*}

The precision curves agree where both are well measured [Fig.~\ref{fig:pt}(a)]. At \E{-4}, \E{-6} and \E{-8} rad the ratio of our $f(\eps)$ to pooltool's is 0.97 [0.85, 1.11], 1.10 [0.86, 1.39] and 1.15 [0.68, 1.87], so the curves agree within sampling error, which at \E{-8} rad is large. The exponents agree within 0.03, and the error grows by nearly the same factor per second, \E{1.47} here and \E{1.59} in pooltool. At \E{-2} rad ours is higher, 0.62 against 0.54, as expected near the ceiling from its higher potting rate. At \E{-10} rad too few outcomes change for a comparison (0.005 here and 0.012 in pooltool, with overlapping 95\% intervals).

The potting rate does not agree. Pooltool pots 0.39 balls per break against our 0.54, over a quarter fewer, and the cause is not known. Its cushion returns a rolling ball at the same speed as ours, and both use the same pocket geometry. The difference may lie in how the pack breaks up, or in impacts with stun or backspin, where the two cushion models differ. Break by break, the outcomes agree only at chance level (0.39, with chance 0.40). That is expected of a chaotic system, and it is a warning against trusting any single simulated break.

The two simulators split the pack into very different numbers of collisions, 16 per break here against 58 in pooltool, yet give nearly the same precision curve from \E{-4} to \E{-8} rad. In this comparison the gain per collision depends on the model and the precision curve, within its errors, does not. For a 9-ball break the two agree less closely, within about a quarter from \E{-4} to \E{-6} rad, and at \E{-8} rad far fewer of our outcomes change than pooltool's (supplementary material).

\subsection{Sensitivity to the physical parameters}\label{sec:sens}

We repeat the 14 m/s measurement for each parameter at a low and a high value (300 breaks per variant): cloth sliding friction, rolling resistance, ball--ball friction, contact stiffness, contact damping, cushion restitution, sidespin decay, and the pocket mouths, 16 variants in all (full table in the supplementary material). The exponent rises in every variant from 0.06--0.12 between \E{-2} and \E{-4} rad to 0.18--0.36 between \E{-6} and \E{-8} rad. Between \E{-8} and \E{-10} rad, where few outcomes change, it is 0.24--0.67, and in three variants lower than in the interval before. The gain per collision stays at 2.6--$2.9\times$.

The parameters move the level of the curve, not its shape. Rolling resistance and contact damping matter most. At a rolling resistance of 0.005 the break pots 0.74 balls and $f(\E{-6})=0.30$; at 0.02 it pots 0.43 and $f(\E{-6})=0.17$. With half the contact damping it pots 0.79 balls and $f(\E{-6})=0.28$. Wider pockets raise the potting rate by 7--15\% but leave $f(\eps)$ almost unchanged.

Livelier cushions need finer aim. Against $e_c=0.85$, our cushions pot about as many balls (0.54 against 0.48, a difference within the error) but keep them moving longer, with 16.2 ball--ball collisions per break against 13.0 and a median total gain of \E{6.96} against \E{5.69} m/rad. That costs up to about a decade of precision, in the direction the total gain of Sec.~\ref{sec:gain} predicts (supplementary material).

\subsection{The curve in bits, and where the human stands}\label{sec:bits}

How much of the outcome does a given precision fix? Let $H(B)$ be the Shannon entropy, in bits, of the outcome over human breaks, and $H_b(\eps)$ the entropy of the outcomes of break $b$ when its aim is shifted at random within $\pm\eps$. The bits fixed at precision $\eps$ are
\begin{equation}
I(\eps)=H(B)-\left\langle H_b(\eps)\right\rangle_b ,\label{eq:bits}
\end{equation}
averaged over breaks. Everything but the aim is held exactly. An entropy estimated from few replays is too low, because rare outcomes are missed, and an aim that decides nothing would then seem to fix something. We therefore use 200 replays per break at the five coarsest precisions, 24 at the finer ones, where few outcomes occur, and an estimator that allows for unseen outcomes (supplementary material).\cite{chao} With 200 outcomes drawn from unrelated breaks it falls 0.03 bits short of $H(B)$, so an aim that decides nothing would seem to fix only that much. We also express a precision as a number of bits of aim, $\log_2(1\ \mathrm{rad}/\eps)$.

\begin{figure}[t]
\centering\includegraphics{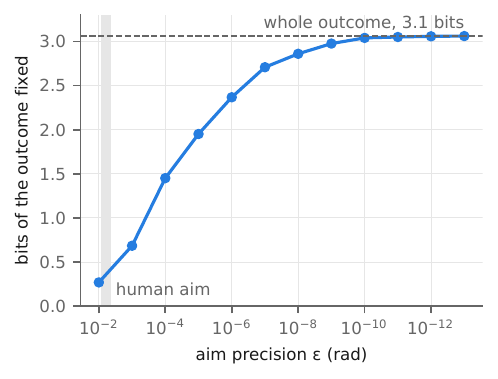}
\caption{How much of the outcome a given precision fixes, Eq.~(\ref{eq:bits}), for the front stroke at 14 m/s (300 breaks; 200 replays per precision down to \E{-6} rad, 24 beyond). The outcome is the set of balls potted, which carries 3.1 bits (dashed line). The gray band marks an assumed human aim spread of 0.25\textdegree{} to 0.5\textdegree.}\label{fig:bits}
\end{figure}

Over 40\,500 human breaks at 14 m/s, the outcome carries 3.06 bits for which balls are potted (378 distinct sets) and 1.38 bits for how many. The entropy belongs to this ensemble and depends on the human errors we assume. Figure~\ref{fig:bits} shows $I(\eps)$ from 300 breaks: 0.27 bits are fixed at \E{-2} rad, 1.45 at \E{-4}, 2.37 at \E{-6} and 2.86 at \E{-8} rad. This is the curve of Sec.~\ref{sec:meas} in other units: the uncertainty left over falls with an exponent of 0.22 from \E{-4} to \E{-7} rad, and 0.37 from \E{-7} to \E{-11} rad.

The human aim is one point on this curve. The three bits are the spread that the player's own errors produce, so that player fixes none of them. With everything else held exactly, an aim uncertain by 0.25\textdegree, \ee{4}{-3} rad, fixes only about 0.4 of the three and leaves 2.6 open. An aim spread of 0.25\textdegree{} to 0.5\textdegree{} is about 7--8 bits of aim, against about 43 for this simulator (Sec.~\ref{sec:resolution}).

Fixing the whole outcome takes far more. We call a break fixed at the coarsest precision tested from which no replay changes, there or at any finer one. Shifting the aim alone, the set of potted object balls becomes fixed at 23.9 bits of aim on average at 14 m/s (median 23.3, maximum 43.2), leaving out one break of 300 that is still not fixed at \E{-13} rad. This number depends on how hard one looks: with 3, 6, 12 or all 24 replays per precision the mean is 20.7, 22.1, 23.2 and 23.9 bits, and it is still rising. We therefore use it only to compare strokes measured in the same way. When any of the six stroke numbers may be shifted, each in its own unit and with 30 replays (Sec.~\ref{sec:meas}), the mean runs from 17.2 bits at 9 m/s to 27.3 bits at 20 m/s (Table~\ref{tab:strokes}). It does not measurably grow with the balls potted: 23.8 bits of aim for breaks that pot nothing and 23.3 for two-ball breaks. The data are too few beyond two balls.

\section{What sets the precision}\label{sec:sets}

\subsection{The total error gain}\label{sec:gain}

Let $\Delta(\eta)$ be the distance between the final positions of two breaks whose aims differ by $\eta$, taken over all 22 balls (the square root of the summed squared displacements). The total error gain of a break is
\begin{equation}
G=\frac{\Delta(\eta)}{\eta}\quad\text{for small }\eta,\label{eq:gain}
\end{equation}
in meters per radian. We measure it on the 3\,000 breaks per stroke of Sec.~\ref{sec:meas}, with shifts of \E{-12}, \E{-10} and \E{-8} rad, taking the largest shift that keeps $\Delta$ below 1 cm. In 0.2\% of breaks at 9 m/s, 3.5\% (front) and 5.0\% (side) at 14 m/s and 22\% at 20 m/s even \E{-12} rad gives more, and $G$ is then only known to exceed \E{10} m/rad; the medians are not affected. Table~\ref{tab:strokes} compares the four strokes.

\begin{table*}[t]
\caption{The four strokes. The balls potted are counted on separate, larger samples of 15\,000 or 30\,000 breaks.}\label{tab:strokes}
\centering\small
\begin{tabular}{@{}lcccc@{}}
\toprule
 & Front 9 m/s & Front 14 m/s & Side 14 m/s & Front 20 m/s\\
\midrule
Mean balls potted & 0.30 & 0.54 & 0.48 & 0.83\\
Ball--ball collisions per break & 13.2 & 16.1 & 14.7 & 19.7\\
Error gain per collision & $2.4\times$ & $2.7\times$ & $3.1\times$ & $2.7\times$\\
Total error gain $G$, median (m/rad) & \E{5.33} & \E{6.96} & \E{7.30} & \E{8.60}\\
Precision, $\log_{10}\eps^*$ at $f=0.1$ (rad) & $-5.29$ & $-7.12$ & $-7.55$ & $-9.14$\\
Length $\ell=\eps^*G$ (m) & 1.1 & 0.7 & 0.6 & 0.3\\
Margin window, mean $\log_{10}W_m$ (rad) & $-5.28$ & $-6.74$ & $-7.10$ & $-8.28$\\
Bits to fix the outcome (mean) & 17.2 & 22.8 & 23.0 & 27.3\\
\bottomrule
\end{tabular}
\end{table*}

Let $\eps^*$ be the precision at which a given fraction $f$ of outcomes still changes, read from Fig.~\ref{fig:curve}(a) without any use of the gain. A linear estimate suggests how the two are related. An outcome changes when the final error, $G\eps$, is about as large as the margin $\ell$ by which some ball misses or enters a pocket, so
\begin{equation}
\eps^*\approx\frac{\ell}{G}.\label{eq:law}
\end{equation}
This would be exact for one smooth map with one margin. The open question is whether the margins are alike enough, from break to break and from stroke to stroke, for the gain alone to set the scale.

Roughly, they are [Fig.~\ref{fig:pt}(b)]. The gain spans 3.3 decades between the four strokes, and at a given $f$ from 0.3 down to 0.03 the length $\ell$ changes by a factor of four to six. But the fall is somewhat steeper than Eq.~(\ref{eq:law}): the slope of $\log\eps^*$ against $\log G$ is $-1.09$ at $f=0.3$ and between $-1.18$ and $-1.23$ from $f=0.2$ to 0.03, and the 95\% bootstrap intervals exclude $-1$ (supplementary material). Part of the excess comes from the ceiling of $f$, which differs between strokes. At a fixed share of the ceiling, $f/f_\infty=0.15$, 0.1 or 0.05, the slope is $-0.97$, $-1.02$ and $-1.07$, and $\ell$ changes by a factor of 1.9 only; nearer the ceiling the slope is shallower, $-0.86$ at 0.3 and $-0.68$ at 0.5. We made this second comparison after seeing the first, so it is a description and not a test. The soft stroke at 5 m/s extends the range of the gain to five decades (its median is \E{3.37} m/rad). Its $f$ never exceeds 0.07. At a fixed $f$ it can therefore be compared only at 0.05 and 0.03, and there it breaks the law: the slope over five strokes is $-1.41$ and $-1.39$, and $\ell$ varies by a factor of more than 100. For this stroke those levels are already two thirds and two fifths of its ceiling, while for the others they are about a tenth or less. At a fixed share of the ceiling, $f/f_\infty\le0.15$, the five strokes give slopes of $-0.86$ to $-0.92$, with $\ell$ the same within a factor of five to seven. So the law needs the ceiling to be taken into account once strokes differ this much. Two other measures of the four strokes agree: the bits needed to fix the outcome (Table~\ref{tab:strokes}) give a slope of $-0.92$, and the windows found by scanning (Sec.~\ref{sec:lemma}) give $-1.19$ between 14 and 20 m/s. The length $\ell$ depends on the $f$ chosen and is not a physical length of the table.

Four strokes are few points for a law. A stronger test looks inside one stroke, where the gain also varies widely from break to break. For the 200 scanned breaks per stroke of Sec.~\ref{sec:lemma} we compare the gain of each break, measured from final positions, with its window $W$, measured from the potted balls alone. Leaving out breaks whose gain is only bounded, the slope of $\log W$ against $\log G$ is $-0.83$ [$-0.93$, $-0.72$] at 14 m/s and $-0.95$ [$-1.06$, $-0.83$] at 20 m/s, with rank correlations $-0.66$ and $-0.69$. If the gain is read from final distances below 1 mm or 0.1 mm instead of 1 cm, more breaks are left out and the slope is $-0.81$ and $-0.88$ at 14 m/s, and $-0.80$ and $-0.65$ at 20 m/s. From the third of breaks with the smallest gain to the third with the largest, the mean window narrows from \E{-4.4} to \E{-6.9} rad at 14 m/s and from \E{-5.6} to \E{-8.5} rad at 20 m/s. So the gain sets the scale break by break as well. It leaves a scatter of 1.3 to 1.4 decades, about as large as the spread of the gain itself, and at 14 m/s the slope is somewhat shallower than $-1$, as noise in the gain would make it.

The margin window $W_m$ of Sec.~\ref{sec:margins} also falls with the gain, with a slope of $-0.92$. That is not an independent test, because $W_m$ is a pocket margin divided by an error gain. What matters is the total gain, not how it divides into collisions. The gain per collision ranges from $2.4\times$ to $3.1\times$ between strokes and depends on how collisions are counted (Sec.~\ref{sec:pt}), so we do not present it as a material property.

Equation~(\ref{eq:law}) is a scale, not yet a sharp law, and a test we wrote down in advance, in a dated note that we did not deposit publicly, shows it. Before rerunning with the matched cushions we predicted that $\log_{10}\eps^*$ at $f=0.03$ would move toward finer precision by 0.70 times the change in $\log_{10}$ of the median total gain, within $\pm0.4$ decades, in comparisons that varied the cushions, the stroke, the estimate and the simulator. The slope 0.70 came from the one pair of runs available, with no error bar. The prediction fails. Of its five parts, by the rules of the note, two pass, two fail and one is mixed. At $e_c=1.19$ the precision moves beyond the finest one measured; pooltool and the front stroke at 14 m/s each miss by 0.6 decades; and the scanned windows at 20 m/s, the largest miss, by 1.1. Pooling the seven comparisons that measure $\eps^*$ itself, whose slopes range from 0.13 to 1.35, a joint bootstrap over breaks gives 0.96, with a 95\% interval of 0.61 to 1.22, which contains both 0.70 and 1. A slope taken from a single pair was sharper than the data allow, and the tolerance was narrower than the noise of most tests, which used 120 to 300 breaks each. The full evaluation is in the supplementary material.

\subsection{Predicting the curve from pocket margins}\label{sec:margins}

The windows can be predicted one ball at a time. For each object ball $i$ we record the margin $s_i$ by which it misses or enters its nearest pocket, and how that margin moves with the aim, $g_i=ds_i/d\theta$. The outcome is then expected to change when the aim shifts by $u_i=-s_i/g_i$, and the smallest $|u_i|$ is the margin window $W_m$ of the break. A crossing does not always change the outcome, so each one is given a probability $p_i$ that depends only on the size of the margin, calibrated by replaying breaks just beyond their predicted window. At 14 m/s it falls from 0.90 for the smallest margins to 0.12 for the largest. The predicted curve is
\begin{equation}
f_{\mathrm{pred}}(\eps)=\left\langle\frac1\eps\int_0^\eps\frac12\sum_{\pm}\Bigl[\,1-\!\!\prod_{0<\pm u_i<x}\!\!(1-p_i)\Bigr]dx\right\rangle_b,\label{eq:pred}
\end{equation}
where the sum is over the two directions of the aim, the product over the balls whose crossing lies within a shift $x$, and the average over 1\,200 breaks per stroke. Breaks whose outcome already changes in the replays that measure $g_i$, at \E{-12} and \E{-10} rad, are counted as changed from that shift on. Nothing in Eq.~(\ref{eq:pred}) is fitted to $f(\eps)$.

The prediction is good down to fine scales. From \E{-2} to \E{-7} rad it lies between 0.90 and 1.30 times the measured value for all four strokes, and down to \E{-9} rad between 0.98 and 1.34 at 14 and 20 m/s. Where few outcomes change it is too low: 0.7 and 0.3 of the measured value at 9 m/s at \E{-8} and \E{-9} rad, and 0.5 to 0.9 at the other strokes at \E{-10} and \E{-11} rad. To within about a third, then, over most of the curve, a break is decided by balls that pass close to pockets. A ball that is badly deflected only reshuffles the outcome; a ball that grazes a jaw decides it.

\subsection{From windows to the exponent: a lemma}\label{sec:lemma}

For a given break and direction of the aim, let the window $W$ be how far the aim can move before the outcome first changes. (It is one-sided and found from the outcome itself, unlike $W_m$.) Suppose the outcome changes exactly when a shift reaches the window. For uniform shifts a break and direction with $W<\eps$ then changes with probability $1-W/\eps$, so that
\begin{equation}
\begin{gathered}f(\eps)=S-K,\qquad S=\Pr(W<\eps),\\ K=\mathbb E\!\left[\frac W\eps\,\mathbf 1(W<\eps)\right],\end{gathered}\label{eq:SK}
\end{equation}
with probability and expectation over breaks and both directions. Equivalently $f(\eps)=\eps^{-1}\int_0^\eps\Pr(W<w)\,dw$. Differentiating gives $df/d\ln\eps=S-f=K$, and therefore
\begin{equation}
\alpha(\eps)=\frac{K}{S-K}.\label{eq:lemma}
\end{equation}
This is an identity under that one assumption, not a law of the dynamics. Its meaning is clearest in the variable $x=\ln(1/\eps)$. Let $Q(x)$ be the probability that $\ln(1/W)$ exceeds $x$, and $h=-Q'/Q$ its hazard rate. Then
\begin{equation}
\alpha(x)=\frac{\int_0^\infty h(x+s)\,Q(x+s)\,e^{-s}\,ds}{\int_0^\infty Q(x+s)\,e^{-s}\,ds},\label{eq:hazard}
\end{equation}
a weighted mean of the hazard over scales finer than $\eps$. The exponent rises when windows become rarer, per decade, at finer scales. A constant hazard gives a constant exponent, a classical fractal; a rising hazard gives a slim fractal.

At coarse precision an outcome can change and change back within one shift, so the nearest window overstates $f$, by a factor of 1.7 to 2.3 from \E{-4} to \E{-8} rad at 14 m/s: on the same 200 breaks it gives 0.35 at \E{-6} rad, and all windows together 0.16. The slope suffers less. On 200 breaks per stroke with every boundary found by scanning, the lemma, which uses only the nearest window, matches the exponent of the full scan within 0.07 from \E{-4} to \E{-7} rad at both 14 and 20 m/s, and within 0.16 at \E{-8} and \E{-9} rad. The measured hazard of $\ln(1/W)$ rises from 0.01 to 0.43 per unit of $\ln$ at 14 m/s, and from 0.002 to 0.36 at 20 m/s. In these scans $\log_{10}W$, with $W$ taken at the lower edge of its cell of a quarter decade, has mean $-5.80$, standard deviation 1.82 and skewness $-0.45$ at 14 m/s, and $-7.75$, 2.11 and 0.11 at 20 m/s.

\subsection{Why windows become rarer: two compatible readings}\label{sec:why}

The first reading is settling. Let $P$ be the fraction of trajectories not yet settled and $\lambda$ the Lyapunov exponent on the chaotic saddle. In doubly transient chaos the settling rate $\kappa$, defined by
\begin{equation}
\frac{dP}{dt}=-\kappa(t)\,P,\label{eq:settle}
\end{equation}
grows in time as energy is lost.\cite{motter} For a saddle with one unstable direction, Kantz and Grassberger (Ref.~\citenum{kantz}, Eqs.~3.4 and 4.1; see also Ref.~\citenum{altmann}, Eq.~29) proposed
\begin{equation}
D_1=1-\frac\kappa\lambda\label{eq:kg}
\end{equation}
for the partial information dimension $D_1$ of the saddle along its unstable direction. They derived it exactly only for piecewise-linear one-dimensional maps and checked it numerically on several two-dimensional maps. The basin boundary is the stable manifold of the saddle, smooth along it and Cantor-like across it; Ref.~\citenum{mcdonald}, Sec.~4.1, shows this structure for a horseshoe map. We assume that its partial dimension across it equals that of the saddle along its unstable direction. With $\alpha=D-d$ this gives
\begin{equation}
\alpha\approx\frac\kappa\lambda.\label{eq:kl}
\end{equation}

Equation~(\ref{eq:kl}) is approximate. The exponent needs the box-counting dimension, which Kantz and Grassberger give only to first order, for small $\kappa/\lambda$ (their Eq.~2.12a), while ours reaches 0.7; we use the closed-system growth rate; a break of 22 balls has many unstable directions, not one; and reading $\kappa/\lambda$ as a hazard per unit of $\ln(1/\eps)$ is our interpretation. Measured at 14 m/s on 800 breaks, the settling rate per collision rises from 0.00 to 0.49, while the error grows by a factor 2.7, or 1.0 in natural log units, per collision. So $\kappa/\lambda$ rises from about 0 to about 0.5, a size similar to the hazard of the windows. After so many assumptions this is suggestive only.

The second reading, which is ours, is collisional. A window is a pocket margin divided by an error gain, and the gain is a product of a limited and random number of random collision gains, about 16 per break. The logarithm of such a product is roughly normal, and a normal variable, like any with a log-concave density, has a rising hazard.

The data do not separate the two. Both explain a rising hazard. The second needs no chaotic saddle, so the rising exponent alone does not show that there is one. A second measure, the boundary basin entropy, is at \E{-7} to \E{-9} rad close to the value of a smooth boundary (supplementary material), as expected if most breaks then have a single boundary point within reach. It does not decide between the two readings either.

\section{The odds of potting many balls}\label{sec:odds}

The precision curve says how much of a typical break the stroke decides. This section asks how rare the untypical breaks are. Two costs must be kept apart: the cost of finding an outcome, which is its rarity, and the cost of repeating it, which is the precision of the stroke that reproduces it. The first is a search cost. Only the second can be compared with what a player, or a simulator, can deliver. All probabilities below are for the assumed human errors of Table~\ref{tab:param}.

\subsection{The odds per ball}\label{sec:perball}

We measure $P(k)$, the probability that a human break pots at least $k$ balls, in two ways. The first is plain Monte Carlo, from the 60\,000 starting breaks of the subset runs of each stroke. The second, for the rarer counts, is subset simulation,\cite{au} which writes a small probability as a product of larger ones,
\begin{equation}
P(k)=\prod_{j=1}^{k}\Pr(\text{at least }j\mid\text{at least }j-1).\label{eq:subset}
\end{equation}
The 36 random inputs $\mathbf z$ of a break (cue position, aim, speed, tip side and height, and the 15 red positions in their rack gaps) are standard normal variables. Each level keeps the breaks that pot at least $j$ balls and grows new ones from them. In place of the component-wise Metropolis step of Ref.~\citenum{au} we use a preconditioned Crank--Nicolson move of all 36 inputs,\cite{cotter}
\begin{equation}
\mathbf z'=\sqrt{1-\sigma^2}\,\mathbf z+\sigma\boldsymbol\xi,\label{eq:pcn}
\end{equation}
where $\boldsymbol\xi$ is a fresh standard normal vector and the step size $\sigma$ is spread evenly in logarithm from \E{-6} to 1. The move preserves the normal distribution, so it is accepted whenever the new break still pots at least $j$ balls. The levels are the ball counts, not adaptive thresholds. We use 10\,000 breaks per level and six independent runs per stroke.

\begin{figure}[t]
\centering\includegraphics{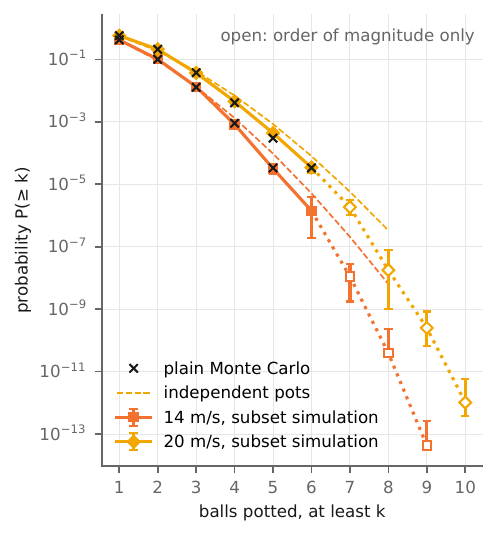}
\caption{Probability that a human break pots at least $k$ balls. Filled symbols: subset simulation, mean of six replicates of 10\,000 breaks per level, with the range of the replicates that reached $k$; a replicate that did not counts as zero in the mean. Open symbols ($k\ge7$) are reliable only to an order of magnitude. Crosses: plain Monte Carlo, a separate set of 30\,000 breaks per stroke. Dashed lines: independent pots, each ball with a fixed chance per meter beyond its first 0.75 m (2.4\% at 14 m/s, 2.2\% at 20 m/s), given its travel.}\label{fig:odds}
\end{figure}

Table~\ref{tab:odds} and Fig.~\ref{fig:odds} give the results. Up to $k=4$ the two methods agree: plain Monte Carlo gives 0.42, 0.10, \ee{1.3}{-2} and \ee{7.3}{-4} at 14 m/s, and 0.58, 0.21, \ee{3.7}{-2} and \ee{4.2}{-3} at 20 m/s. Up to $k=5$ the six runs agree within a factor of 2, and at $k=6$ within 21 at 14 m/s and 2 at 20 m/s. From $k=7$ the values are orders of magnitude only, and $k=8$ at 14 m/s rests on the one run of six that reached it. The surviving breaks descend from one to twelve ancestors and may miss important regions of the input space; Au and Beck\cite{au} note that the method does not guarantee that its chains reach all such regions, and that the estimate is biased when they do not.

\begin{table}[t]
\caption{Probability that a human break pots at least $k$ balls. Subset simulation, mean of six runs, with the range of the runs in parentheses.}\label{tab:odds}
\centering\small
\begin{tabular}{@{}cll@{}}
\toprule
$k$ & Front 14 m/s & Front 20 m/s\\
\midrule
1 & 0.42 & 0.58\\
2 & 0.10 & 0.21\\
3 & \ee{1.3}{-2} & \ee{3.7}{-2}\\
4 & \ee{8.3}{-4} (7.1--9.9) & \ee{4.5}{-3} (4.1--4.9)\\
5 & \ee{3.2}{-5} (2.1--3.7) & \ee{4.4}{-4} (3.8--5.2)\\
6 & \ee{1.4}{-6} (0.2--3.9) & \ee{3.4}{-5} (2.3--4.5)\\
7 & $\sim\ee{1}{-8}$ & $\sim\ee{2}{-6}$\\
8 & $\sim\ee{4}{-11}$ & $\sim\ee{2}{-8}$\\
\bottomrule
\end{tabular}
\end{table}

The odds do not depend on the time step within our counting errors. We replayed the 60\,000 starting breaks of each stroke at half the contact time step. Individual breaks change, but the counts of breaks potting at least $k$ balls change by about 1\% or less for $k$ up to 3, and by less than 1.5 counting errors beyond. The rarer levels were not repeated.

The factor per extra ball grows: from the second ball to the sixth it is 4.2, 7.6, 16, 26 and 23 at 14 m/s, and 2.7, 5.7, 8.2, 10 and 13 at 20 m/s; beyond that it is known only roughly, about 20 to 300. The decay is faster than geometric, although at 14 m/s the last two factors do not differ within the scatter of the runs. A model in which each ball is potted independently, with a fixed chance per meter traveled, gives the first few counts but overstates the odds of four balls or more (supplementary material).

\subsection{Exact strokes that survive}\label{sec:exact}

A stroke that pots many balls is the most extreme outcome of the model, so it is exactly where numerical artifacts hide (Sec.~\ref{sec:test}). We accept a break as a record only if (i) it pots the same balls at four contact time steps, (ii) no event along it raises the kinetic energy, and (iii) its total ball travel is normal.

Every extreme break that we sampled fails the first test. The best break of each subset-simulation run pots 6--9 balls at 14 m/s and 8--10 at 20 m/s at the working time step. All twelve are clean in energy and travel, and all twelve change with the time step. Subset simulation selects the extreme outcomes of the model at one time step, and those sit on knife edges. Stability tracks the aim window, here the largest aim shift that keeps the same balls potted in all of 20 replays. Of the 33 breaks we tested, eight of the ten with a window of \E{-8} rad or more are stable under the time step, and only three of the 23 with \E{-9} rad or less are.

Stable breaks do lie close by. Around each of the twelve we tried small random changes of the 36 inputs, of relative size \E{-10} to \E{-3}, and kept those that pot the same balls at five time steps. Within a few hundred tries at most, this gave stable breaks of at least five balls next to ten of the twelve: up to eight at 14 m/s and six at 20 m/s.

\begin{table*}[t]
\caption{Exact breaks that survive a change of time step. The aim window here is the largest power of ten within which all of 400 random aim shifts leave the set of potted balls exactly the same, at the working time step. The strokes are given in hexadecimal in the supplementary material. We count balls, not points: a color potted on the break is a foul (Ref.~\citenum{wpbsa}, Sec.~3, 3(g) and 11(b)(iii)).}\label{tab:exact}
\centering\small
\begin{tabular}{@{}cllcl@{}}
\toprule
Balls & Stroke & Balls potted & Colors & Aim window (rad)\\
\midrule
1 & front 14 m/s & one red & 0 & \E{-6}\\
2 & front 14 m/s & two reds & 0 & \E{-8}\\
3 & front 14 m/s & three reds & 0 & \E{-8}\\
4 & searched, fixed rack, 12.3 m/s & four reds & 0 & \E{-8}\\
5 & front 14 m/s, neighbor & five reds & 0 & \E{-8}\\
6 & front 14 m/s, neighbor & black + 5 reds & 1 & \E{-6}\\
7 & front 14 m/s, neighbor & black + 6 reds & 1 & \E{-8}\\
8 & front 14 m/s, neighbor & black + 7 reds & 1 & \E{-9}\\
\bottomrule
\end{tabular}
\end{table*}

\begin{figure}[t]
\centering\includegraphics{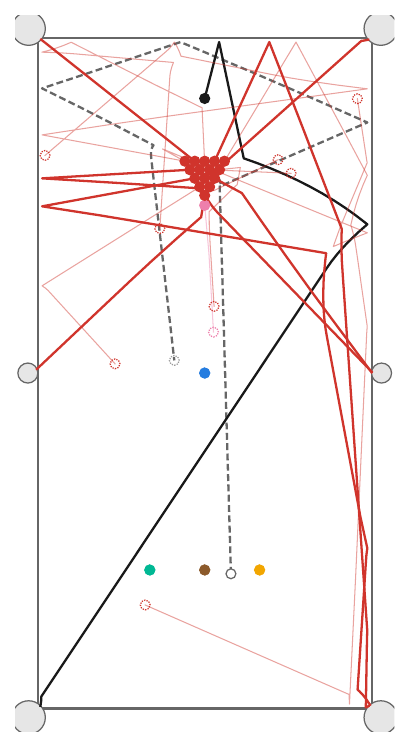}
\caption{The stable 8-ball break: a break of the front stroke at 14 m/s that pots the black and seven reds, with an aim window of \E{-9} rad and the same outcome at nine contact time steps. 111 events in 7.7 s. Bold: the potted balls; dashed: the cue ball; faint: the other balls. Filled discs mark the start, dotted circles where unpotted balls stop. The animation (ancillary file \texttt{animation.mp4}) shows the break in real time and then slowed four times.}\label{fig:stable}
\end{figure}

Table~\ref{tab:exact} lists the exact breaks that survive. All are stable at four time steps or more: 8, 4, 2 and $1\times\E{-7}$ s for the human breaks, $0.5\times\E{-7}$ s in addition for the neighbors, and 4, 2, 1 and $0.5\times\E{-7}$ s for the searched stroke. The 4-ball stroke comes from a search on the regulation rack with no gaps, which varies good strokes at random and closes near misses by steering along measured sensitivities (supplementary material). Rows 1--3 are one stable human break for each count. The last four are neighbors of sampled breaks, found as described above. They are possible human breaks, with inputs no more extreme than those of the sampled ones, but they were searched for, so their existence says nothing about the odds of Table~\ref{tab:odds}. The 8-ball break pots the same balls at nine time steps, from 8 down to $0.125\times\E{-7}$ s [Fig.~\ref{fig:stable}].

The window does not narrow steadily with the ball count: the 6-ball break has a window of \E{-6} rad, as wide as that of the 1-ball break. In the 2-ball and 7-ball breaks the listed balls fall even for shifts up to \E{-6} rad, but further balls sometimes fall with them. At 20 m/s the breaks of up to 4 balls that we tested have windows of \E{-8} rad or less. None of these strokes is within human reach: an aim error of \ee{4}{-3} rad is 4\,000 times larger than the widest window.

\subsection{Can one stroke pot all 21?}\label{sec:all}

In the idealized model a one-stroke clearance is proved to exist for two specially built layouts,\cite{kantor,kantorproof} and is conjectured for the opening position. For the realistic break we can only say how hard it would be. Energy is not the obstacle. Rolling each of the 21 object balls straight into the nearest pocket, 22.3 m in all, takes at least 3.9 J/kg, and a cue ball at 14 m/s carries 98 J/kg, 25 times as much. The breaks themselves show the same margin: in the 8-ball break of Table~\ref{tab:exact} the balls travel 41 m in total.

Finding a clearance, if one is possible at all, is another matter. Extrapolating $P(k)$ to $k=21$ gives very different answers, depending on how the factor per ball continues. If it stays at its last measured value, the estimates run from \E{-21} (20 m/s) to \E{-42} (14 m/s, subset data to $k=8$, whose last value comes from a single run). If it keeps growing linearly they reach \E{-45}; if it grows exponentially, \E{-67}. The further the data reach, the rarer the estimate becomes. These extrapolations run 13 balls or more beyond the data and carry no error bar. All they show is that blind search is hopeless. For the idealized model the earlier work extrapolated to about \E{-12}, from 30\,000 uniformly random strokes whose counts fell by a constant factor of about 3.7 per ball.\cite{kantor} The two estimates differ in the model and in how strokes are drawn, and here the factor grows with each ball.

Repeating one is a question of precision, which varies inversely with the total gain (Sec.~\ref{sec:gain}), and the gain grows with every collision. With the measured gains per collision, a clearance that strikes each ball once needs 26--34 bits of aim; with two collisions per ball, 52--69; with three, 78--103. Only the first is within the simulator's resolution of about 43 bits, and even it is near or beyond the \E{-8} rad, about 27 bits, to which a change of time step moves a single break (Sec.~\ref{sec:resolution}). These figures assume average collisions, and the layout matters greatly: of the two layouts proved to clear in the idealized model, a chain of twenty thin cuts has an aim window of \ee{9.5}{-43} rad, about 140 bits, while a cluster of short, fuller contacts has one of at least \ee{9.4}{-4} rad, about 10 bits.\cite{kantorproof} So a clearance found in this simulator would have to show, like the strokes of Table~\ref{tab:exact}, that it survives a change of time step, and only one that strikes each ball about once has much chance to.

The odds measure how hard a clearance is to find, not whether one exists. One feature of the model bears on that question: the potted balls respond strongly to one combination of the stroke numbers only. In 43 measured strokes of 3--5 balls, the second singular value of the potted balls' response to the six stroke numbers is a median \ee{2}{-5} of the first, and below \E{-2} in all of them. So near a good stroke the outcome behaves as if the stroke had one number, not six. Whether any stroke clears the table from the break, in a realistic model, stays open.

\section{Pool: the same chaos at another depth}\label{sec:pool}

We ran the same analysis for pool on a 9-ft table: 9-ball, 10-ball and 15-ball racks, with professional and WPA pockets (details in the supplementary material). The exponent rises in every pool break, from 0.06--0.12 between \E{-2} and \E{-4} rad to 0.28--0.45 between \E{-4} and \E{-6} rad. Fixing the outcome takes 18--21 bits, against snooker's 17--27. A 9-ball break at 10.7 m/s is shorter, about 5 collisions, and each collision amplifies more, $6.1\times$ against 2.4--$3.1\times$, but the total gain, \E{4.9} m/rad, is lower than snooker's \E{5.3}--\E{8.6}. Extrapolated as in Sec.~\ref{sec:all}, a full 9-ball or 10-ball clearance, if possible, has odds of about \E{-8} to \E{-13}, and a 15-ball one \E{-13} to \E{-19}, against \E{-21} or less for snooker. With nine or ten balls, repeating one takes nearly the precision of snooker: 22--24 bits against 26--34 with one collision per ball, and 45--47 against 52--69 with two. With 15 balls about half of snooker's is enough, 15 and 30 bits, because each collision amplifies less, $2.0\times$. What separates 9-ball and 10-ball from snooker is more how rare a clearance is than how precise it must be.

The same search finds a 9-ball stroke that pots 5 balls and a 15-ball stroke that pots 7, both stable at four time steps, with aim windows of \E{-8} and \E{-7} rad.

\section{Discussion and conclusion}\label{sec:disc}

How precisely must a snooker break be struck? For nine outcomes in ten to stay the same, the aim must be right to \E{-5.3} rad at 9 m/s, \E{-7.1} at 14 m/s and \E{-9.1} at 20 m/s. At \E{-12} rad about 0.05\% of the outcomes still change at 14 m/s and 0.9\% at 20 m/s. Averaged over breaks, fixing the outcome takes 17 to 27 bits of stroke precision, if fixed means that none of 30 replays changes; more replays would raise the figure. A player, with the aim error we assume, delivers about 7 or 8 bits of aim. That alone, with all else exact, leaves open about 2.6 of the three bits that the outcome holds.

What tracks that precision is the total error gain of the break. Between four hard strokes the gain changes by more than three decades, and the measured precision follows its inverse within a factor of about six, falling somewhat faster than the inverse; between breaks of one stroke the same relation holds with a wider scatter. How the gain divides into collisions matters little: a second simulator, which splits the pack into three to four times as many collisions, gives the same curve within sampling error from \E{-4} to \E{-8} rad. The link is a scale, not yet a sharp law, and our attempt at a sharper prediction, written down in advance, failed.

The exponent rises from about 0.2 to about 0.7 between \E{-6} and \E{-12} rad at 14 m/s. This is consistent with doubly transient chaos, which is known, but a mixture of smooth windows of different widths would give it too, and our data do not separate the two. New are the measurement in a many-body collision system, the inverse relation between the precision needed and the total gain, and the agreement of two simulators that treat the pack differently.

There is also a lesson for simulating chaotic systems. Precision tests exposed errors in our solver that ordinary Monte Carlo statistics did not show, and one error that the precision tests could not show either. The statistics survived its correction; the record breaks did not. We suggest three checks for any study of rare outcomes in a chaotic simulation: test the separation of nearby runs against the size of the shift, down to the last digit of the arithmetic; accept a record only if it survives a change of time step; and look for approximations that depend on neither, because no such test will find them.

The study has clear limits. Four of our five strokes are hard ones, chosen to spread the pack, and may not be typical of play; at 5 m/s, the softest, a break rarely pots a ball. We found no data on real snooker breaks to compare with; the only check against real tables is in pool, where 10-ball and 8-ball roughly agree and 9-ball does not. The two simulators disagree on how many balls a break pots. And the bits of the outcome, the share that an uncertain aim leaves open, and all the odds of Sec.~\ref{sec:odds} depend on the human errors we assume.

In an idealized model one stroke can pot all 21 balls from a layout built for it; from the opening position the question is open there too. In the realistic model the best reproducible break we found pots eight, and potting more grows rare quickly. A clearance, if possible at all, would be far too rare to meet by chance. Whether one exists stays open, and it turns on how many independent directions the outcome has. It is also open whether steering can reach beyond 8 balls, whether a simpler model can predict the breakup of the pack, and whether the total gain tracks the precision in other games of chance, such as coins, dice and roulette.

\section*{Supplementary material}

The supplementary material, an ancillary file of this arXiv submission, holds the numerical errors in full, the test of the window lemma, the settings of the second simulator, two side models of the potting odds, the search and steering method, the extrapolations to 21 balls, the full parameter and sensitivity tables, the evaluation of the failed prediction, the pool results, the exact strokes in hexadecimal, the boundary basin entropy, and the values behind Figs.~\ref{fig:curve}--\ref{fig:bits}.

\begin{acknowledgments}
This work received no funding.
\end{acknowledgments}

\section*{Author declarations}

\noindent\emph{Conflict of interest.} The author has no conflicts to disclose.

\noindent\emph{Author contributions.} Avner Kantor: Conceptualization, Formal Analysis, Investigation, Methodology, Software, Validation, Visualization, Writing -- Original Draft, Writing -- Review \& Editing.

\section*{Data availability}

The simulation code, the data behind the figures and the exact strokes of Secs.~\ref{sec:exact} and~\ref{sec:pool} are openly available on GitHub.\cite{dataset} The repository also holds the main run scripts, including those for the comparison with pooltool 1.0.1 (Ref.~\citenum{kiefl}). The raw runs and the scripts behind the tables are available from the author upon reasonable request.

\end{document}